\documentclass[aip,article-title,amsmath,amssymb,reprint]{revtex4-1}
\usepackage[T1]{fontenc}
\usepackage{graphicx}
\usepackage{xcolor}
\usepackage{hyperref}
\hypersetup{colorlinks=true,linkcolor=blue,citecolor=blue,urlcolor=blue}
\newcommand{\ket}[1]{\lvert #1\rangle}
\newcommand{\bra}[1]{\langle #1\rvert}
\newcommand{\braket}[2]{\langle #1\vert #2\rangle}
\newcommand{\eq}{\mathrm{eq}}

\begin{document}

\title{Floquet states resolved: band, orbital, and layer character from real-time TDDFT}
\author{Benshu Fan}
\email[Corresponding author: ]{benshu.fan@mpsd.mpg.de}
\affiliation{Max Planck Institute for the Structure and Dynamics of Matter, Luruper Chaussee 149, 22761 Hamburg, Germany}
\affiliation{The Hamburg Centre for Ultrafast Imaging, Hamburg, Germany}

\author{Umberto De Giovannini}
\affiliation{Max Planck Institute for the Structure and Dynamics of Matter, Luruper Chaussee 149, 22761 Hamburg, Germany}
\affiliation{Dipartimento di Fisica e Chimica-Emilio Segr\`e, Universit\`a degli Studi di Palermo, Via Archirafi 36, 90123 Palermo, Italy}

\author{Hannes H\"ubener}
\affiliation{Max Planck Institute for the Structure and Dynamics of Matter, Luruper Chaussee 149, 22761 Hamburg, Germany}

\author{Angel Rubio}
\email[Corresponding author: ]{angel.rubio@mpsd.mpg.de}
\affiliation{Max Planck Institute for the Structure and Dynamics of Matter, Luruper Chaussee 149, 22761 Hamburg, Germany}
\affiliation{Initiative for Computational Catalysis, The Flatiron Institute, 162 Fifth Avenue, New York, NY 10010, USA}

\begin{abstract}

Identifying the electronic character of dressed states provides microscopic insight into light-induced band shifts, gaps, and hybridization in Floquet-engineered materials. We present a set of analysis tools, implemented in the real-time time-dependent density-functional theory (TDDFT) code \texttt{Octopus} for both scalar and spinor wavefunctions, that resolve this character from first principles. Floquet harmonics reconstructed from the time-dependent Kohn-Sham states are projected onto the field-free Kohn-Sham bands and onto pseudo-atomic orbitals, yielding complex overlap coefficients and their weights. Summing atomic weights over selected sites resolves layer and sublattice contributions, and integrating the squared harmonic norms over the Brillouin zone gives a Floquet density of states. We apply the approach to monolayer 1H-WS$_2$ with spin-orbit coupling and to Bernal bilayer graphene. In WS$_2$, spin-allowed interband coupling near the optically active valley gives valence-derived sidebands substantial conduction-band character, and vice versa, with corresponding changes in their W $d$-orbital composition. In bilayer graphene driven by left circularly polarized light, the harmonics at the edges of the light-induced gap near K come mainly from non-dimer sites and have opposite layer character. These tools resolve the microscopic makeup of individual Floquet harmonics directly from real-time simulations, linking first-principles dynamics to photoemission and optical probes of Floquet matter.
\end{abstract}
\maketitle

\section{Introduction}

Periodic light fields reshape electronic band structures through coherent light-matter coupling.\cite{HsiehDemond2017,DelaTorre2021,bao2022light} Floquet theory describes periodically driven states through quasienergies and time-periodic wavefunctions, whose Fourier harmonics give rise to spectral replicas separated by the photon energy.\cite{rudner2020floquet,DelaTorre2021} Time- and angle-resolved photoemission spectroscopy (TrARPES) has provided experimental access to Floquet physics including replicas,\cite{WangYH2013,Aeschlimann2021Survival} Floquet-Volkov interference,\cite{mahmood2016selective,choi2025observation,merboldt2025observation,bao2025floquet,li2026floquet} polarization-selective hybridization,\cite{zhou2023pseudospin,zhou2023Floquet} light-induced gaps,\cite{fei2026observation,Wang2026Graphite,wang2026} Floquet optical selection rules,\cite{SYZhou2024spot,fragkos2026symmetry} and other dynamical processes.\cite{ito2023build,bielinski2025floquet,fragkos2026,chassot2026floquet,Cai2026Occupation,kim2026,pareek2026driving} These spectral features raise the question of which field-free states the drive mixes and how their contributions are distributed among the harmonics of each Floquet state.

On the theoretical side, TrARPES has been investigated using nonequilibrium Green's-function approaches,\cite{sentef2015theory,perfetto2019pump,schuler2020circular,xiao2025interaction,Gadge2026FloquetSidebands,stefanucci2026unified} time-dependent adiabatic GW,\cite{chan2023giant,pareek2026driving} and first-principles real-time TDDFT simulations.\cite{de2017first,hubener2018phonon,neufeld2022time,Rubio2024JPCM,fan2025floquet} Building on real-time TDDFT, our recent work developed a Floquet reconstruction for first-principles simulations of solids.\cite{li2026first} Overlaps between propagated states separated by one driving period define a representation of the evolution operator, from which quasienergies and Floquet wavefunctions are reconstructed. Their Fourier harmonics provide the weights of an extended-zone spectrum and access to the real-space structure of individual sidebands. The norm of a harmonic determines its total spectral weight, but does not resolve its contributions from particular field-free bands, atomic orbitals, or lattice sites. Explicit projections provide this complementary information and connect the reconstructed harmonics to familiar descriptors of equilibrium electronic structure.

Building on our real-time Floquet method for extracting and unfolding Floquet states,\cite{li2026first} we extend the Floquet analysis in \texttt{Octopus}\cite{tancogne2020octopus,tancogne2026extending} to resolve their equilibrium-band, atomic-orbital, layer, and sublattice character, including spin-orbit coupling (SOC), together with their energy-resolved spectral weight via a Floquet density of states (DOS). Projections onto field-free Kohn-Sham (KS) states identify the band composition of each harmonic, while projections onto pseudo-atomic orbitals resolve its local electronic character. These descriptions are complementary because harmonics with similar local orbital weights can have different equilibrium-band compositions. Summing atomic projection weights over selected sites provides layer- and sublattice-resolved descriptors, while the integration of the squared harmonic norms in the Brillouin zone (BZ) gives the Floquet DOS. The implementation evaluates these quantities from the same reconstructed harmonics, supports scalar wavefunctions and spinors including SOC, and retains complex projection coefficients together with their squared moduli.

We demonstrate the analysis for monolayer 1H-WS$_2$ and Bernal bilayer graphene. Valley-selective optical coupling\cite{sie2015valley} in WS$_2$ provides a setting for tracing the equilibrium-band and W $d$-orbital composition of the harmonics, including the distinct interband mixing channels introduced by SOC. Bernal bilayer graphene provides site and layer degrees of freedom: interlayer coupling distinguishes vertically aligned dimer sites from non-dimer sites and shapes the low-energy bands.\cite{McCann2013} We use site- and layer-resolved projections to identify the electronic composition of the harmonics bordering the light-induced gap near K. In the following, we formulate the projection and DOS methodology, outline the computational setup, and discuss these two applications in detail.

\section{Methodology}
\label{sec:method}

\subsection{Floquet analysis from real-time propagation}
\label{sec:reconstruction}

We briefly review the real-time Floquet analysis developed in our previous work, which provides the quasienergies and harmonic wavefunctions used in the projections and DOS analysis below.\cite{li2026first} At each crystal momentum $\mathbf k$, real-time TDDFT propagates $N_p$ initially orthonormal KS states $\ket{\psi_{i\mathbf k}(t)}$, including the occupied states and selected unoccupied states. The propagation starts from the ground state at $t=0$, and the Floquet analysis begins at $t_0$. Once the time-dependent KS Hamiltonian along this trajectory is specified, all propagated states evolve under the same linear operator,
\begin{equation}
\ket{\psi_{i\mathbf k}(t)}
=\hat U_{\mathbf k}(t,t_0)\ket{\psi_{i\mathbf k}(t_0)}.
\label{eq:linearity}
\end{equation}
We use atomic units, with $\hbar=1$. The KS and Floquet states are represented by their cell-periodic parts and may be scalar wavefunctions or two-component spinors. Inner products include integration over the simulation cell and summation over spinor components. For collinear spin polarization, the equations apply separately to each spin channel, whose label is suppressed. For a Hamiltonian periodic over the analysis interval, $\hat H_{\mathbf k}(t+T)=\hat H_{\mathbf k}(t)$, Floquet solutions have the form
\begin{align}
\ket{\Psi_{\alpha\mathbf k}(t)}
&=e^{-iE_{\alpha\mathbf k}(t-t_0)}
\ket{\phi_{\alpha\mathbf k}(t)},
\label{eq:floquet}\\
\ket{\phi_{\alpha\mathbf k}(t)}
&=\sum_{n\in\mathbb Z}e^{in\Omega (t-t_0)}
\ket{u^{(n)}_{\alpha\mathbf k}}.
\label{eq:fourier}
\end{align}
Here, $\Omega$ is the angular frequency of the drive, $T=2\pi/\Omega$ is the driving period, and $\ket{\phi_{\alpha\mathbf k}(t+T)}=\ket{\phi_{\alpha\mathbf k}(t)}$. We choose one quasienergy representative $E_{\alpha\mathbf k}$ in a Floquet zone of width $\Omega$ for each mode $\alpha$. With the Fourier convention in Eq.~\eqref{eq:fourier}, harmonic $n$ contributes at energy $E_{\alpha\mathbf k}-n\Omega$. For a finite pulse, the reconstruction is applied over the selected time window, with a Floquet interpretation when the KS dynamics is approximately periodic within that window.

The mode at the start of the interval satisfies
\begin{equation}
\hat U_{\mathbf k}(t_0+T,t_0)\ket{\phi_{\alpha\mathbf k}(t_0)}
=\lambda_{\alpha\mathbf k}\ket{\phi_{\alpha\mathbf k}(t_0)},
\label{eq:floquetcond}
\end{equation}
with $\lambda_{\alpha\mathbf k}=e^{-iE_{\alpha\mathbf k}T}$. Expanding this mode in the propagated-state basis,
\begin{equation}
\ket{\phi_{\alpha\mathbf k}(t_0)}
=\sum_{i=1}^{N_p}c_{\alpha i}(\mathbf k)
\ket{\psi_{i\mathbf k}(t_0)},
\label{eq:expansion}
\end{equation}
gives the one-cycle overlap matrix and its eigenvalue equation,
\begin{align}
U_{ij}(\mathbf k)
&=\braket{\psi_{i\mathbf k}(t_0)}{\psi_{j\mathbf k}(t_0+T)},
\label{eq:overlap}\\
\sum_{j=1}^{N_p}U_{ij}(\mathbf k)c_{\alpha j}(\mathbf k)
&=\lambda_{\alpha\mathbf k}c_{\alpha i}(\mathbf k).
\label{eq:eigen}
\end{align}
The quasienergies follow from $E_{\alpha\mathbf k}=-\arg(\lambda_{\alpha\mathbf k})/T$. If the propagated states span a subspace that is invariant under one-period evolution, the one-cycle overlap matrix is unitary and its eigenvectors yield the exact Floquet modes in that subspace. Otherwise, Eq.~\eqref{eq:eigen} gives the eigenmodes of the projected one-period propagator. The normalized right eigenvectors provide the reconstruction coefficients $c_{\alpha i}(\mathbf{k})$. We fix the overall phase of each eigenvector by choosing its largest-magnitude component to be real and positive.

The coefficients reconstruct the periodic part throughout the interval,
\begin{equation}
\ket{\phi_{\alpha\mathbf k}(t)}
=e^{iE_{\alpha\mathbf k}(t-t_0)}
\sum_{i=1}^{N_p}c_{\alpha i}(\mathbf k)
\ket{\psi_{i\mathbf k}(t)},
\label{eq:periodicpart}
\end{equation}
from which the harmonic wavefunctions are obtained as
\begin{equation}
\ket{u^{(n)}_{\alpha\mathbf k}}
=\frac{1}{T}\int_{t_0}^{t_0+T}\!dt\,
e^{-in\Omega(t-t_0)}\ket{\phi_{\alpha\mathbf k}(t)}.
\label{eq:harmonic_integral}
\end{equation}
For a one-cycle analysis, this integral is evaluated using $N_t=2n_{\max}+1$ stored snapshots:
\begin{equation}
\begin{split}
\ket{u^{(n)}_{\alpha\mathbf k}}\simeq
\frac{1}{N_t}\sum_{s=0}^{N_t-1}
e^{i(E_{\alpha\mathbf k}-n\Omega)(t_s-t_0)}
{}\sum_{i=1}^{N_p}c_{\alpha i}(\mathbf k)
\ket{\psi_{i\mathbf k}(t_s)}.
\end{split}
\label{eq:harmonic}
\end{equation}
Here $n=-n_{\max},\ldots,n_{\max}$,
$t_s=t_0+s\Delta t_s$, and
$\Delta t_s=\Delta t\lfloor T/(N_t\Delta t)\rfloor$,
where $\Delta t$ is the propagation time step. The analysis start and endpoint are rounded to propagation steps. The quasienergy extraction remains tied to the one-cycle interval $T$.

We denote the norm of the $n$th harmonic $\|u^{(n)}_{\alpha\mathbf k}\|$ by $w^{(n)}_\alpha(\mathbf k)$. Its square is
\begin{equation}
\begin{split}
\left[w^{(n)}_\alpha(\mathbf k)\right]^2
&=\braket{u^{(n)}_{\alpha\mathbf k}}{u^{(n)}_{\alpha\mathbf k}}\\
&=\sum_\sigma\int_{\rm cell}d\mathbf r\,
\left|u^{(n)}_{\alpha\mathbf k,\sigma}(\mathbf r)\right|^2\\
&\simeq\sum_{p,\sigma}\Delta V_p\,
\left|u^{(n)}_{\alpha\mathbf k,\sigma}(\mathbf r_p)\right|^2.
\end{split}
\label{eq:weight}
\end{equation}
Here $\sigma$ labels the wavefunction components: one for a scalar state or an individual collinear spin channel, and two for a spinor. The real-space coordinate is $\mathbf r$, and $\mathbf r_p$ and $\Delta V_p$ are the spatial quadrature points and their volume weights. The implementation uses the squared norm directly in the DOS. All harmonic amplitudes, projections, and DOS weights below are evaluated in the velocity gauge at fixed canonical momentum $\mathbf{k}$.

\subsection{Projection onto equilibrium bands}
\label{sec:band}

Equilibrium-band projection identifies the field-free KS states contributing to each harmonic. At the same momentum $\mathbf k$, the reference states satisfy
\begin{equation}
\hat H^{\eq}_{\mathbf k}\ket{\psi^{\eq}_{m\mathbf k}}
=\epsilon^{\eq}_{m\mathbf k}\ket{\psi^{\eq}_{m\mathbf k}},
\qquad m=1,\ldots,N_p.
\label{eq:eqstates}
\end{equation}
For ground-state initialization, $\ket{\psi^{\eq}_{m\mathbf k}}=\ket{\psi_{m\mathbf k}(0)}$; these initial states are retained as a fixed reference. The complex overlap and its absolute weight are
\begin{align}
C^{(n)}_{m\alpha}(\mathbf k)
&=\braket{\psi^{\eq}_{m\mathbf k}}{u^{(n)}_{\alpha\mathbf k}},
\label{eq:bandproj}\\
P^{(n)}_{m\alpha}(\mathbf k)
&=\left|C^{(n)}_{m\alpha}(\mathbf k)\right|^2.
\label{eq:bandweight}
\end{align}
The indices $m$ and $\alpha$ label the equilibrium bands and reconstructed Floquet modes, respectively. The inner product includes the real-space integration weights and, for spinors, sums the component overlaps before taking the squared modulus. The coefficient retains phase information in the chosen reference convention, while $P^{(n)}_{m\alpha}(\mathbf k)$ measures the contribution of band $m$ to the harmonic.

\subsection{Projection onto atomic orbitals}
\label{sec:ao}

Atomic-orbital (AO) projections resolve the contribution of each atomic
site and orbital to a Floquet harmonic. For atom $I$ at
$\boldsymbol{\tau}_I$, we construct localized orbitals from the
pseudopotential radial functions and real spherical harmonics,
\begin{equation}
    \chi_{I\mu}(\mathbf{r})
    = R_{I,\nu l}(\rho_I)\,
      Y_{l m_l}(\hat{\boldsymbol{\rho}}_I),
    \qquad \mu=(\nu,l,m_l),
    \label{eq:pao}
\end{equation}
where $\boldsymbol{\rho}_I=\mathbf{r}-\boldsymbol{\tau}_I$,
$\rho_I=|\boldsymbol{\rho}_I|$, and
$\hat{\boldsymbol{\rho}}_I=\boldsymbol{\rho}_I/\rho_I$.
The index $\nu$ labels the radial functions for a given $l$, and
$m_l=-l,\ldots,l$ labels the real spherical harmonics. For $l=1$, the
functions with $m_l=-1,0,1$ correspond to the $p_y$, $p_z$, and $p_x$
orbitals, respectively, in the Cartesian frame of the simulation.
As in the equilibrium orbital analysis, each localized orbital is
truncated and normalized on its atomic sphere.

For a Floquet harmonic at wave vector $\mathbf{k}$, the Bloch sum of
orbital $\mu$ on atom $I$ is
\begin{equation}
    \Phi_{I\mu\mathbf{k}}(\mathbf{r})
    = \sum_{\mathbf{R}} e^{-i\mathbf{k}\cdot\mathbf{R}}\,
      \chi_{I\mu}(\mathbf{r}-\mathbf{R}),
    \label{eq:blochsum}
\end{equation}
where $\mathbf{R}$ runs over lattice translations. In the phase convention used by \texttt{Octopus}, where Bloch states are written as $\psi_{\mathbf{k}}(\mathbf{r})=e^{-i\mathbf{k}\cdot\mathbf{r}}u_{\mathbf{k}}(\mathbf{r})$, the cell-periodic part of this Bloch sum is
\begin{equation}
    \chi_{I\mu\mathbf{k}}(\mathbf{r})
    = e^{i\mathbf{k}\cdot\mathbf{r}}\,
      \Phi_{I\mu\mathbf{k}}(\mathbf{r}).
    \label{eq:ao_cell_periodic}
\end{equation}
We project spinor component $\sigma$ of the cell-periodic Floquet
harmonic onto this orbital using the unit-cell inner product,
\begin{equation}
    A^{(n)}_{I\mu,\alpha\sigma}(\mathbf{k})
    = \braket{\chi_{I\mu\mathbf{k}}}
             {u^{(n)}_{\alpha\mathbf{k},\sigma}}.
    \label{eq:ao}
\end{equation}
The AO output records the complex amplitude and its squared modulus
for each component. Summing the squared moduli gives the weight of
orbital $\mu$ on atom $I$,
\begin{equation}
    Q^{(n)}_{I\mu,\alpha}(\mathbf{k})
    = \sum_{\sigma}
      \left|A^{(n)}_{I\mu,\alpha\sigma}(\mathbf{k})\right|^2.
    \label{eq:aoweight}
\end{equation}
For scalar wavefunctions, the sum over $\sigma$ contains a single term.

To obtain the weight of angular component $(l,m_l)$ on element $X$,
we sum over radial functions and over all atoms of that element in the
unit cell,
\begin{equation}
    Q^{(n)}_{X,lm_l,\alpha}(\mathbf{k})
    = \sum_{I\in X}\sum_{\nu}
      Q^{(n)}_{I(\nu,l,m_l),\alpha}(\mathbf{k}).
    \label{eq:speciesweight}
\end{equation}
These weights are computed directly from the overlaps in
Eq.~\eqref{eq:ao}, without overlap-matrix orthogonalization or
additional normalization of the Bloch sums or weights.

\subsection{Floquet density of states}
\label{sec:dos}

Summing the squared harmonic norms over a BZ mesh gives the Floquet DOS.\cite{rudner2020floquet} Using the same Fourier convention as in Eq.~\eqref{eq:fourier}, the Floquet DOS is
\begin{equation}
D_F(\varepsilon)
=\sum_{\mathbf k}q_{\mathbf k}\sum_{\alpha=1}^{N_p}\sum_{n\in\mathbb Z}
\left[w^{(n)}_\alpha(\mathbf k)\right]^2
\delta\!\left(\varepsilon-E_{\alpha\mathbf k}+n\Omega\right).
\label{eq:floquet_dos}
\end{equation}
Here $\varepsilon$ is the spectral energy and $q_{\mathbf k}$ is a BZ integration weight, with $\sum_{\mathbf k}q_{\mathbf k}=1$. The index $\alpha$ counts each mode once in the chosen Floquet zone, and $n$ places its harmonic contributions at $E_{\alpha\mathbf k}-n\Omega$.

Each term can equivalently be expressed through the zeroth harmonic of a shifted Floquet representative. For replica $r$, define
\begin{align}
E_{\alpha^\prime\mathbf k}
&=E_{\alpha\mathbf k}-r\Omega,\label{eq:replica_energy}\\
\ket{\phi_{\alpha^\prime\mathbf k}(t)}
&=e^{-ir\Omega(t-t_0)}\ket{\phi_{\alpha\mathbf k}(t)}.
\label{eq:replica_periodic}
\end{align}
These transformations leave the physical state in Eq.~\eqref{eq:floquet} unchanged. Substitution into Eq.~\eqref{eq:fourier} gives
\begin{equation}
\ket{u^{(0)}_{\alpha^\prime\mathbf k}}
=\ket{u^{(r)}_{\alpha\mathbf k}},
\qquad
w^{(0)}_{\alpha^\prime}(\mathbf k)
=w^{(r)}_\alpha(\mathbf k).
\label{eq:replica_zero}
\end{equation}
Equation~\eqref{eq:floquet_dos} therefore sums the squared zeroth-harmonic norm of every extended-zone replica. Keeping only $n=0$ for the original one-zone representatives would retain only their central-harmonic contributions.

Numerically, the implementation sums the retained harmonics and replaces the delta function with a normalized Lorentzian,
\begin{equation}
L_\eta(x)=\frac{\eta}{\pi(x^2+\eta^2)},
\qquad \int_{-\infty}^{\infty}L_\eta(x)\,dx=1,
\label{eq:dos_lorentzian}
\end{equation}
where $\eta>0$ is the half-width at half-maximum. The computed DOS is
\begin{equation}
\begin{split}
D_{F,\eta}(\varepsilon)
={}&\sum_{\mathbf k}q_{\mathbf k}\sum_{\alpha=1}^{N_p}
\sum_{n=-n_{\max}}^{n_{\max}}\left[w^{(n)}_\alpha(\mathbf k)\right]^2\\
&\times L_\eta\!\left(\varepsilon-E_{\alpha\mathbf k}+n\Omega\right).
\end{split}
\label{eq:floquet_dos_numerical}
\end{equation}
Each Lorentzian term has integrated weight $q_{\mathbf k}[w^{(n)}_\alpha(\mathbf k)]^2$ and a full width at half maximum of $2\eta$. For collinear spin polarization, the formula is evaluated separately for each spin channel and the code sums the two spin-resolved DOS. The BZ sum requires an integration mesh, while a high-symmetry path supplies the momentum-resolved band plots.

\section{Computational details}
\label{sec:compdetails}
Ground-state calculations, real-time TDDFT simulations, and Floquet
analyses were performed using the real-space code \texttt{Octopus} on its \texttt{floquet\_analysis} development branch.\cite{li2026first} The Perdew-Burke-Ernzerhof (PBE) exchange-correlation functional and norm-conserving pseudopotentials from the PseudoDojo library were employed. Periodic boundary conditions were applied only within the layer plane. The real-space grid spacing was set to $0.4$~Bohr, and the BZ was sampled on a $\Gamma$-centered $12\times12\times1$
$k$-point mesh for the ground-state calculations. The relative density convergence threshold for the self-consistent KS calculations was $10^{-6}$, while the eigensolver tolerance was $10^{-7}$. For the TDDFT calculations, the time-dependent KS orbitals were propagated with Taylor-expanded exponentials. The time step was chosen so that $T/\Delta t$ is an integer multiple of $N_t$, ensuring exact full-period sampling in Eq.~\eqref{eq:harmonic}, yielding $\Delta t = 0.0693$, $0.0683$, and $0.0698$~a.u.\ ($1.65$--$1.69\times10^{-3}$~fs) for photon energies of $1.7$, $0.9$, and $0.45$~eV, respectively. The ions were fixed, while the Hartree and exchange-correlation potentials were updated from the evolving electronic density.

For monolayer WS$_2$, a hexagonal primitive cell with an in-plane lattice constant of $3.186$~\text{\AA} was used. The out-of-plane simulation-box length was $18.146$~\text{\AA}. Scalar-relativistic pseudopotentials were used for calculations without SOC, whereas fully relativistic pseudopotentials and two-component spinor wave functions were used when SOC was included. The resulting equilibrium KS band gaps were direct at K/K$'$, with values of $1.806$ and $1.554$~eV without and with SOC, respectively. The system was driven by spatially uniform, monochromatic, in-plane continuous-wave circularly polarized fields, coupled through a vector potential in the velocity gauge. Photon energies of $0.9$ and $1.7$~eV were considered without SOC for the below-gap and near-resonant pumping, while the SOC calculations used $1.7$~eV. For the results presented here, the intensity was $5.0\times10^{10}$~W/cm$^{2}$. Band structures and projections were evaluated along a 112-point path passing through $\mathrm{K}'\text{--}\Gamma\text{--}\mathrm{K}$.

For Bernal bilayer graphene, a four-carbon primitive cell with an in-plane lattice constant of $2.46$~\text{\AA} and an interlayer separation of $3.35$~\text{\AA} was used. The out-of-plane simulation-box length was $20.0$~\text{\AA}. SOC was neglected, and Fermi-Dirac smearing of $0.01$~eV was employed. The system was driven by an in-plane, left circularly polarized continuous field with a photon energy of $0.45$~eV and an intensity of $8\times10^{8}$~W/cm$^{2}$, using the same velocity-gauge coupling described above. The one-dimensional band structures and site-resolved projections in Figs.~\ref{fig:ab-graphene}(b) and (c) were evaluated along a 112-point cut through K parallel to the $\Gamma$--K direction spanning $\pm 0.05$~\AA$^{-1}$. To resolve the two-dimensional dispersion near K, a Cartesian $31\times31$ $k$-point mesh centered at K was used, covering $\lvert\mathrm{k}_{\mathrm{x}}-\mathrm{K}_{\mathrm{x}}\rvert, \lvert\mathrm{k}_{\mathrm{y}}-\mathrm{K}_{\mathrm{y}}\rvert\leq0.03$~\AA$^{-1}$ with a spacing of $0.002$~\AA$^{-1}$ along each direction. Dimer and non-dimer contributions were evaluated from squared $p_z$ atomic-orbital overlaps summed over the vertically aligned and non-dimer carbon sites, respectively. Layer contributions were obtained by summing the squared overlaps over the $s$ and $p$ orbitals of the two carbon atoms within each layer.

The Floquet analysis began after the first propagation time step and covered one optical period, retaining Fourier components with harmonic indices $n=-60,\ldots,60$ (121 samples per period). For monolayer WS$_2$, the Floquet DOS was evaluated on a $\Gamma$-centered $48\times48\times1$ BZ mesh with $n_{\max}=16$ (33 samples per period, same time step), using the squared harmonic norms and Lorentzian broadening with a half-width at half-maximum of $\eta = 0.03$~eV. At this driving intensity, $n_{\max}=16$ retains all non-negligible harmonics while giving an alias period of $33\times1.7~\mathrm{eV}=56.1$~eV, which keeps the aliased images of the W $5s$ and $5p$ semicore states far outside the energy range shown. For Bernal bilayer graphene, the K-valley Floquet DOS  $D_{\mathrm{K}}$ was integrated over the $31\times31$ momentum patch around K (single valley, without a spin-degeneracy factor) with Lorentzian broadening $\eta = 4$~meV.

\section{Results and discussion}
\label{sec:results}

\subsection{Monolayer WS$_2$ without SOC}
\label{sec:ws2_w/o_SOC}

\begin{figure}[t]
\centering
\includegraphics[width=1.0\linewidth]{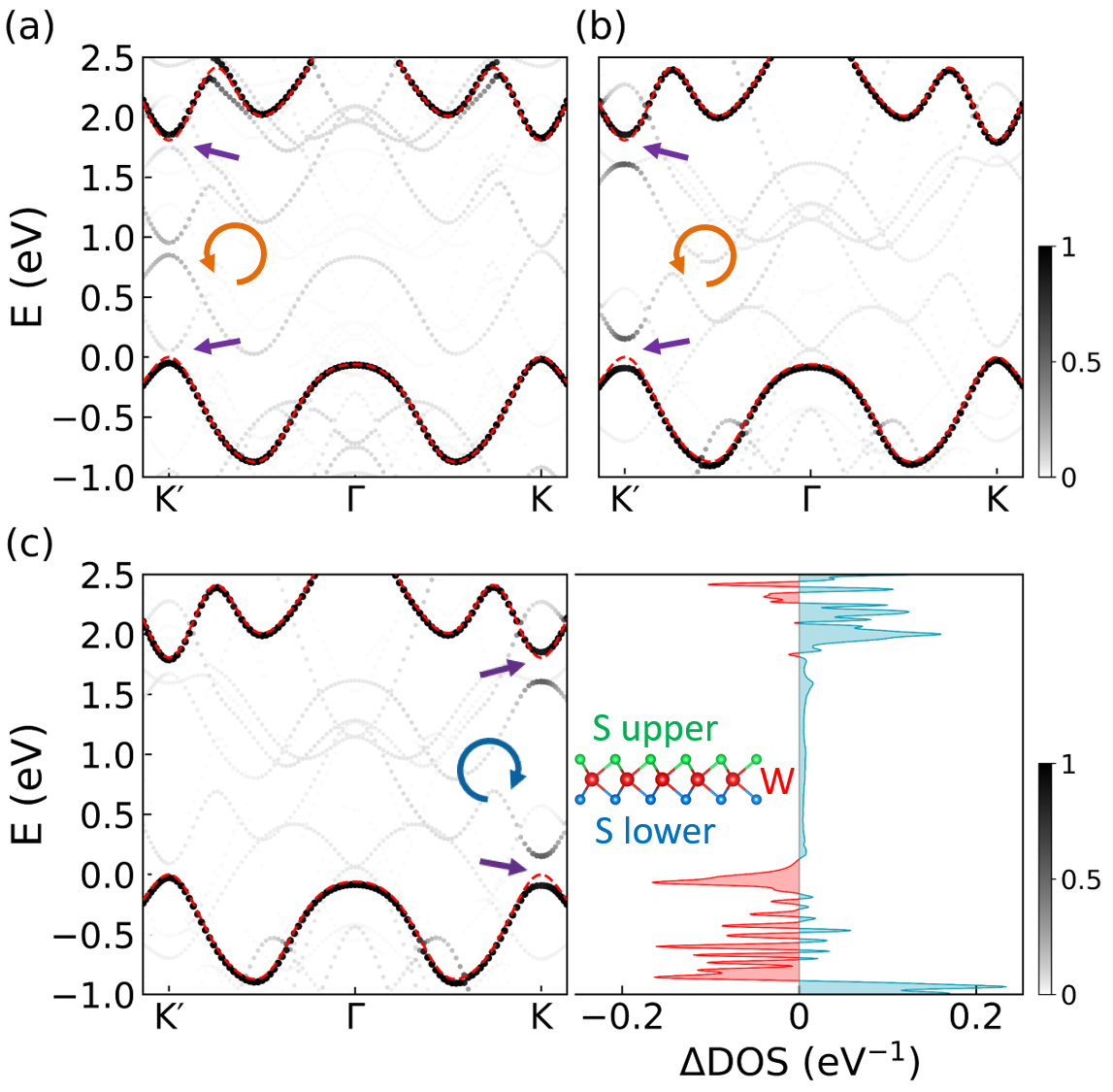}
\caption{(a) Equilibrium (red dashed lines) and Floquet (grayscale) band structures of monolayer WS$_2$, calculated without SOC, along $\mathrm{K}'-\Gamma-\mathrm{K}$ for below-gap driving with LCPL, indicated by the yellow circular arrow. The grayscale encodes the harmonic norm $\lVert u_{\alpha\mathbf{k}}^{(n)}\rVert$, with darker points indicating larger norms. (b) Same as (a), but for near-resonant LCPL driving. (c) Same as (b), but for RCPL, indicated by the blue circular arrow. Purple arrows highlight the light-induced band-edge renormalization. The corresponding light-induced change in the DOS, $\Delta\mathrm{DOS} = D_{F,\eta} - D_{\mathrm{eq},\eta}$, is shown on the right: cyan ($\Delta\mathrm{DOS} > 0$) and red ($\Delta\mathrm{DOS} < 0$) denote increases and decreases in DOS relative to equilibrium, respectively. Both $D_{F,\eta}$ and $D_{\mathrm{eq},\eta}$ use Lorentzian broadening with a half width at half maximum of 30~meV. The inset shows a side view of the WS$_2$ structure, with W atoms in red and upper- and lower-layer S atoms in green and blue, respectively.}
\label{fig:ws2-spectrum}
\end{figure}

We first examine how the driving frequency and chirality modify the Floquet spectrum of monolayer WS$_2$, before resolving the electronic character of its individual harmonics. Without SOC, the equilibrium direct gap at K and K$'$ is 1.806~eV. Figure~\ref{fig:ws2-spectrum}(a) shows the response to left circularly polarized light (LCPL) with a photon energy of 0.9~eV, below the equilibrium direct gap. The purple arrows highlight a weak renormalization of the band edges near K$'$, accompanied by weak Floquet replicas within the equilibrium gap. Near K, the dominant branches remain close to their equilibrium dispersions, and the replicas are substantially weaker. This contrast is consistent with the valley-selective optical Stark effect discussed for monolayer transition-metal dichalcogenides.\cite{sie2015valley,sie2017large,claassen2016all,de2016monitoring,Schuler2022Floquet,fragkos2025floquet}

Increasing the photon energy to 1.7~eV at the same intensity brings the drive closer to the direct gap and enhances the reconstruction near K$'$ in Fig.~\ref{fig:ws2-spectrum}(b). The stronger band-edge renormalization, indicated by the purple arrows, is accompanied by a more pronounced displacement of the dominant valence branch and greater harmonic weight in nearby replicas. Weaker sidebands also appear near K, but without comparable band-edge shifts or discernible hybridization between the valence band (VB) and conduction band (CB). Reversing the chirality to right circularly polarized light (RCPL) transfers the stronger response to K, where the purple arrows now identify the renormalized band edges in Fig.~\ref{fig:ws2-spectrum}(c). These comparisons show how the driving frequency controls the proximity to interband resonances, while the chirality selects the valley with the stronger optical coupling. The light-induced DOS difference $\Delta\mathrm{DOS} = D_{F,\eta} - D_{\mathrm{eq},\eta}$ in Fig.~\ref{fig:ws2-spectrum}(c) complements the momentum-resolved bands by isolating the BZ-integrated redistribution of harmonic spectral weight. It exhibits pronounced negative (depletion) and positive (enhancement) features near the valence- and conduction-band edges, together with a smaller positive contribution extending into the equilibrium gap from the light-induced sidebands.

\subsection{Monolayer WS$_2$ with SOC}
\label{sec:ws2_w_SOC}

\begin{figure*}[t]
\centering
\includegraphics[width=1.0\textwidth]{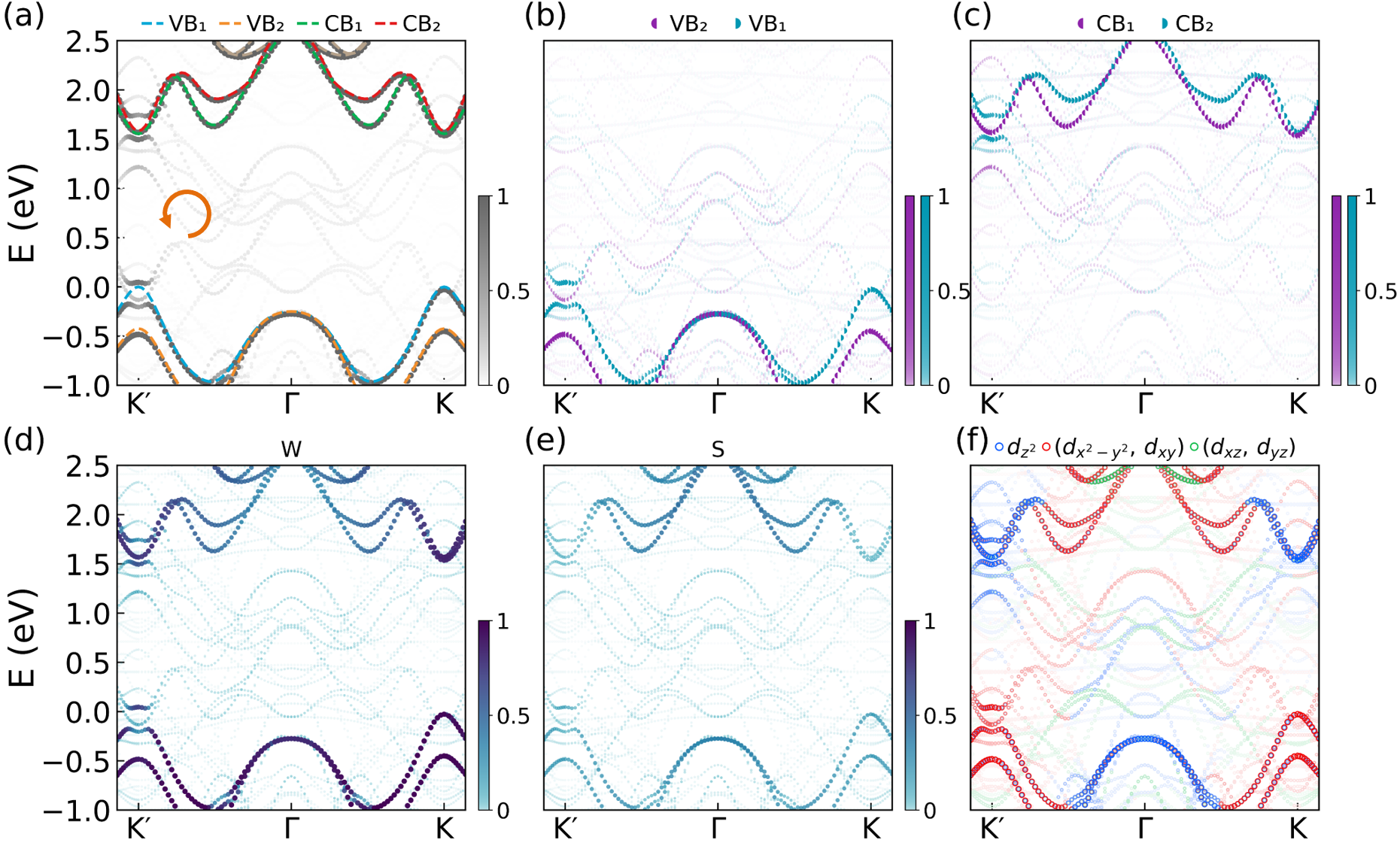}
\caption{(a) Equilibrium (dashed lines) and Floquet (grayscale markers) bands of monolayer WS$_2$ including SOC along $\mathrm{K}'$--$\Gamma$--$\mathrm{K}$ under near-resonant LCPL driving. The highest and next-highest equilibrium valence bands, $\mathrm{VB}_1$ and $\mathrm{VB}_2$, are shown in blue and orange, while the lowest and next-lowest conduction bands, $\mathrm{CB}_1$ and $\mathrm{CB}_2$, are shown in green and red. Other equilibrium bands are light brown. Floquet marker size and shade encode the harmonic-component norm. The yellow circular arrow indicates the pump chirality.
(b,c) Projections of the Floquet harmonic wavefunctions onto the two highest valence bands and the two lowest conduction bands, respectively. The purple left and cyan right half-markers denote $\mathrm{VB}_2$ and $\mathrm{VB}_1$ in (b), and $\mathrm{CB}_1$ and $\mathrm{CB}_2$ in (c). Each half-marker represents the squared overlap with one equilibrium spinor eigenstate; all four projections share an absolute 0--1 scale.
(d,e) W and S atomic-orbital contributions, respectively, obtained by summing squared overlaps with the corresponding atomic orbitals over both spinor components and all radial channels. The S contribution includes both the upper and lower S atoms. These weights are normalized by a single common maximum over both species and all plotted states, preserving their relative magnitudes. In (b)--(e), larger and darker markers indicate greater projection weights, with identical display mappings within each pair of panels.
(f) W $d$-orbital contributions, with $d_{z^2}$ shown in blue circles, ($d_{x^2-y^2}$, $d_{xy}$) in red circles, and ($d_{xz}$, $d_{yz}$) in green circles.}
\label{fig:ws2-projections}
\end{figure*}

Including SOC reduces the equilibrium direct KS gap to 1.554~eV and produces valence- and conduction-band spin splittings of 0.424 and 0.030~eV, respectively, at K and K$'$. We label the highest and next-highest valence bands as VB$_1$ and VB$_2$, and the lowest and next-lowest conduction bands as CB$_1$ and CB$_2$, as indicated in Fig.~\ref{fig:ws2-projections}(a). At K$'$, VB$_1$ and CB$_2$ have predominantly the same out-of-plane spin polarization, as do VB$_2$ and CB$_1$, whereas the spin orientations are reversed at K by time-reversal symmetry. This characteristic spin ordering of monolayer WS$_2$ has been established experimentally and explained by first-principles calculations.\cite{eickholt2018spin,kosmider2013conduction} The corresponding spin-compatible VB$_1$--CB$_2$ and VB$_2$--CB$_1$ transitions have equilibrium KS energy separations of 1.584 and 1.978~eV, respectively. Under LCPL driving at 1.7~eV, Fig.~\ref{fig:ws2-projections}(a) shows pronounced, branch-dependent band renormalization and Floquet hybridization near K$'$, whereas weaker replicas near K remain visible without comparable hybridization. This valley contrast persists from the calculation without SOC, while the additional spin splitting introduces distinct interband detunings. Floquet hybridization is governed by both the spin compatibility of the coupled branches and the helicity-dependent optical matrix elements, consistent with our earlier first-principles study of spin- and valley-selective photon dressing in monolayer WSe$_2$, where spin-resolved TrARPES simulations based on real-time TDDFT reproduced the dressed dispersions obtained from Floquet theory.\cite{de2016monitoring}

The equilibrium-band projections in Figs.~\ref{fig:ws2-projections}(b) and (c) resolve the contributions of the two spin-split VB and CB to the Floquet sidebands. Near K$'$, the strongest interband mixing involves the spin-compatible VB$_1$--CB$_2$ pair: the $\mathrm{CB}_2{-}1$ sideband acquires substantial VB$_1$ character in Fig.~\ref{fig:ws2-projections}(b), while the $\mathrm{VB}_1{+}1$ sideband acquires CB$_2$ character in Fig.~\ref{fig:ws2-projections}(c). Here $\mathrm{VB}_1{+}1$ ($\mathrm{CB}_2{-}1$) denotes the harmonic of the $\mathrm{VB}_1$- ($\mathrm{CB}_2$-)derived Floquet mode shifted up (down) by one photon energy, corresponding to $n=-1$ ($n=+1$) in Eq.~\eqref{eq:fourier}. The other spin-compatible pair, VB$_2$--CB$_1$, exhibits weaker hybridization, consistent with its larger detuning from the 1.7~eV drive. Consequently, the $\mathrm{CB}_1{-}1$ and $\mathrm{VB}_2{+}1$ replicas acquire finite VB$_2$ and CB$_1$ character, respectively [Figs.~\ref{fig:ws2-projections}(b) and (c)]. By contrast, near K and $\Gamma$, the weaker replicas predominantly retain their parent-band character, reflecting weaker interband coupling. These results demonstrate that the electronic composition of individual Floquet harmonics is governed by the spin-compatible optical transitions and their detunings,\cite{de2016monitoring} rather than solely by the equilibrium-band origin of the parent Floquet mode.

To understand how a sideband acquires character from a different equilibrium band, we consider a weak monochromatic perturbation to the equilibrium KS Hamiltonian at fixed $\mathbf k$,
\begin{equation}
\hat H(t)=\hat H^{\eq}+\hat V e^{-i\Omega t}+\hat V^{\dagger}e^{i\Omega t},
\label{eq:weak_drive}
\end{equation}
where the momentum label is suppressed. Here $\hat V$ is the complex operator amplitude of the light-induced KS perturbation, containing the field amplitude and polarization. In the following analysis, the superscripts $0$, $-1$, and $+1$ label the parent component, the upper sideband ($+\Omega$), and the lower sideband ($-\Omega$), respectively, consistent with Eq.~\eqref{eq:fourier}.

Let $\alpha_v$ denote the Floquet mode connected to the equilibrium valence state $\ket{\psi_v^{\eq}}$, whose parent component approaches $\ket{\psi_v^{\eq}}$ as the field vanishes. In the weak-coupling, off-resonant limit ($|V_{mv}|\ll|\epsilon_v^{\eq}+\Omega-\epsilon_m^{\eq}|$), first-order perturbation theory gives its upper sideband as
\begin{align}
\ket{u_{\alpha_v}^{(-1)}}
&\simeq
\left(\epsilon_v^{\eq}+\Omega-\hat H^{\eq}\right)^{-1}
\hat V\ket{\psi_v^{\eq}}
\nonumber\\
&\simeq
\sum_{m=1}^{N_p}\ket{\psi_m^{\eq}}
\frac{V_{mv}}{\epsilon_v^{\eq}+\Omega-\epsilon_m^{\eq}},
\label{eq:sideband_expansion}
\end{align}
where $V_{mv}=\bra{\psi_m^{\eq}}\hat V\ket{\psi_v^{\eq}}$ is the optical matrix element, and $\epsilon_m^{\eq}$ denotes the equilibrium KS eigenenergy of band $m$. Using the overlap definition of Eq.~\eqref{eq:bandproj}, we obtain
\begin{equation}
C_{m\alpha_v}^{(-1)}
=
\braket{\psi_m^{\eq}}{u_{\alpha_v}^{(-1)}}
\simeq
\frac{V_{mv}}{\epsilon_v^{\eq}+\Omega-\epsilon_m^{\eq}}.
\label{eq:sideband_projection_perturbative}
\end{equation}

For a conduction state $c$, defining $\Delta_{cv}=\epsilon_c^{\eq}-\epsilon_v^{\eq}-\Omega$ gives
\begin{equation}
C_{c\alpha_v}^{(-1)}\simeq-\frac{V_{cv}}{\Delta_{cv}},
\qquad
P_{c\alpha_v}^{(-1)}\simeq\frac{|V_{cv}|^2}{\Delta_{cv}^2}.
\label{eq:vb_sideband_cb_character}
\end{equation}
Similarly, the lower sideband of the conduction-derived mode $\alpha_c$ acquires a valence-band contribution,
\begin{equation}
C_{v\alpha_c}^{(+1)}
=
\braket{\psi_v^{\eq}}{u_{\alpha_c}^{(+1)}}
\simeq
\frac{\bra{\psi_v^{\eq}}\hat V^{\dagger}\ket{\psi_c^{\eq}}}
{\epsilon_c^{\eq}-\Omega-\epsilon_v^{\eq}}
=
\frac{V_{cv}^{*}}{\Delta_{cv}}.
\label{eq:cb_sideband_projection}
\end{equation}
When $|\Delta_{cv}|$ becomes comparable to or smaller than $|V_{cv}|$ near one-photon resonance, nonresonant perturbation theory breaks down: $\ket{\psi_v^{\eq}}$ and the one-photon-shifted replica of $\ket{\psi_c^{\eq}}$ hybridize nonperturbatively within the $2\times 2$ rotating-wave Floquet Hamiltonian
\begin{equation}
H_{\mathrm{eff}}=
\begin{pmatrix}
\epsilon_v^{\eq} & V_{cv}^{*} \\
V_{cv} & \epsilon_c^{\eq}-\Omega
\end{pmatrix},
\label{eq:rwa_hamiltonian}
\end{equation}
whose eigenstates yield the bounded cross-band sideband weight
\begin{equation}
P_{c\alpha_v}^{(-1)}
=
P_{v\alpha_c}^{(+1)}
\simeq
\frac{1}{2}\!\left(1-\frac{|\Delta_{cv}|}{\sqrt{\Delta_{cv}^2+4|V_{cv}|^2}}\right).
\label{eq:rwa_mixing}
\end{equation}
Within this two-level approximation, Eq.~\eqref{eq:rwa_mixing} reduces to Eq.~\eqref{eq:vb_sideband_cb_character} for $|V_{cv}|\ll|\Delta_{cv}|$ and saturates at $1/2$ at exact resonance ($\Delta_{cv}=0$), where an avoided crossing opens. Coupling to additional bands and harmonics can further modify the weight in the full TDDFT calculation.

These expressions show that the same optical matrix element produces CB (VB) character in the $\mathrm{VB}{+}1$ ($\mathrm{CB}{-}1$) sideband, with the mixing strength governed by the ratio $|V_{cv}/\Delta_{cv}|$. For the spin-compatible VB$_1$--CB$_2$ transition at K$'$, the equilibrium energy separation of 1.584~eV gives a small negative detuning of $\Delta_{c_2v_1}=-0.116$~eV under the 1.7~eV drive. Moving slightly away from K$'$ increases the equilibrium band separation and drives $\Delta_{c_2v_1}(\mathbf{k})$ through zero, placing this pair in the near-resonant, nonperturbative hybridization regime of Eq.~\eqref{eq:rwa_mixing} and producing the avoided crossings and strong cross-band weights in the $\mathrm{VB}_1{+}1$ and $\mathrm{CB}_2{-}1$ sidebands [Figs.~\ref{fig:ws2-projections}(b) and (c)]. In contrast, the VB$_2$--CB$_1$ transition has a larger positive detuning of $\Delta_{c_1v_2}=0.278$~eV at K$'$ that increases further away from the valley, remaining in the weaker off-resonant regime with finite cross-band character and much smaller band renormalization. Near K, the helicity-dependent optical matrix element suppresses interband coupling, so intraband contributions [$m=v$ in Eq.~\eqref{eq:sideband_projection_perturbative}] leave the replicas predominantly parent-band-like. Because the coupled valence and conduction edges have distinct atomic-orbital character, this interband mixing should directly manifest in the local orbital composition of the sidebands.

\begin{figure*}[t]
\centering
\includegraphics[width=1.0\textwidth]{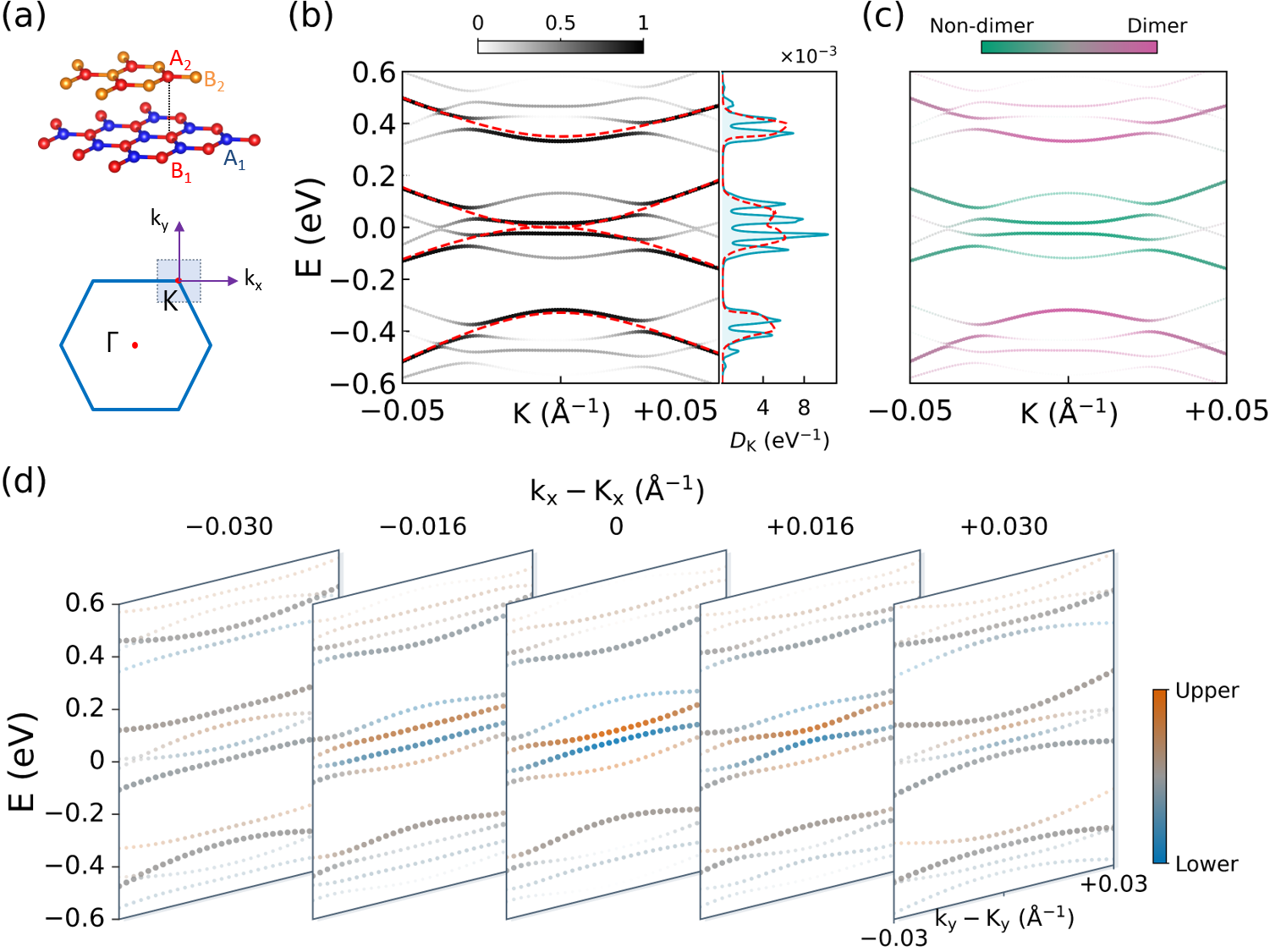}
\caption{(a) Atomic structure (top) and first BZ (bottom) of Bernal bilayer graphene. The lower layer contains sites $A_1$ (blue) and $B_1$ (red), and the upper layer contains sites $A_2$ (red) and $B_2$ (orange). The dotted black line connects the vertically aligned dimer sites $B_1$ and $A_2$, while $A_1$ and $B_2$ are the non-dimer sites. In the BZ, the shaded square marks the momentum region sampled around K for the K-valley DOS $D_{\mathrm{K}}$ in Fig.~\ref{fig:ab-graphene}(b) and the layer-resolved slices in Fig.~\ref{fig:ab-graphene}(d), and the arrows indicate the $k_x$ and $k_y$ directions.
(b) Floquet bands and K-valley DOS $D_{\mathrm{K}}$ under LCPL driving. The band cut passes through K along the $\Gamma$--K direction. Grayscale and marker size encode the Floquet harmonic norm $\lVert u_{\alpha\mathbf{k}}^{(n)}\rVert$, while red dashed curves show the equilibrium bands. The cyan solid and red dashed curves on the right show the driven and equilibrium K-valley DOS $D_{\mathrm{K}}$ integrated over the $31\times31$ momentum patch around K.
(c) Floquet bands resolved by $p_z$ character on the non-dimer
(green) and vertically aligned dimer (magenta) sites. 
(d) Layer-resolved Floquet bands at the five indicated values of
$\mathrm{k_x-K_x}$, scanning $\mathrm{k_y-K_y}$ from $-0.03$ to
$0.03$~\AA$^{-1}$ within each slice.
Blue and orange denote contributions from the lower and upper layers, respectively, summed over their $s$ and $p$ atomic orbitals. In (c) and (d), color indicates relative projected contributions; marker area and opacity increase with the total projection weight.}
\label{fig:ab-graphene}
\end{figure*}

In equilibrium monolayer WS$_2$, first-principles calculations including SOC have established that the conduction-band edges near K and K$'$ are predominantly composed of W $d_{z^2}$ orbitals, whereas the valence-band edges are mainly derived from W $d_{xy}$ and $d_{x^2-y^2}$ orbitals.\cite{shanavas2015effective} Figures~\ref{fig:ws2-projections}(d) and (e) show that the prominent band-edge branches remain predominantly W-derived, with varying S contributions along the momentum path. The W $d$-orbital projections in Fig.~\ref{fig:ws2-projections}(f) reveal predominantly $d_{z^2}$ character at the conduction-band edges near K and K$'$, and $d_{xy}$ and $d_{x^2-y^2}$ character in the valence branches. Near K$'$, the orbital-resolved projections are consistent with the equilibrium-band projections in Figs.~\ref{fig:ws2-projections}(b) and (c): Floquet sidebands acquiring CB character exhibit corresponding $d_{z^2}$ contributions, whereas those acquiring VB character show $d_{xy}$ and $d_{x^2-y^2}$ contributions.

\subsection{Bernal bilayer graphene}
\label{sec:bilayer}

Bernal bilayer graphene provides a complementary setting for resolving the site and layer character of light-dressed states. We label the lower-layer sites as $A_1$ and $B_1$ and the upper-layer sites as $A_2$ and $B_2$ [Fig.~\ref{fig:ab-graphene}(a)]. The vertically aligned $B_1$--$A_2$ pair forms the dimer sites, whereas $A_1$ and $B_2$ are the non-dimer sites.\cite{McCann2013} In equilibrium, two low-energy bands touch at K, while interlayer coupling produces two split-off bands.

Figure~\ref{fig:ab-graphene}(b) compares the equilibrium bands (red dashed lines) with the Floquet spectrum under LCPL driving at a photon energy of 0.45~eV (grayscale). Near K, the two low-energy branches move away from zero energy and open a gap. The split-off branches are also renormalized, with the positive (negative)-energy branch shifting downward (upward). Additional Floquet-induced gaps appear at finite momenta on either side of K, where the dispersing branches hybridize with photon-shifted replicas and undergo avoided crossings.\cite{SuarezMorell2012,fei2026observation,Wang2026Graphite} These spectral changes are clearly reflected in the K-valley DOS $D_{\mathrm{K}}$ integrated over the momentum patch around K [Fig.~\ref{fig:ab-graphene}(b)]. In equilibrium (red dashed line), $D_{\mathrm{K}}$ stays finite near zero energy owing to the quadratic low-energy dispersion, exhibits two split-off lobes at higher energies, and is strongly suppressed in the intermediate energy ranges outside the sampled momentum window. Under LCPL driving (cyan solid line), spectral weight redistributes into sharp band-edge peaks bordering each light-induced gap: at low energies, a deep central dip at $E=0$ marks the gap opening at K, while an outer pair of dips and flanking peaks captures the finite-momentum avoided crossings. In the split-off region, each equilibrium feature splits into two sharp peaks separated by a deep dip, reflecting the partner one-photon avoided crossings between the split-off and low-energy branches, while its inner edge shifts slightly toward zero energy following the band-edge renormalization near K. Weaker outer peaks near $E=\pm 0.48$~eV correspond to one-photon replicas of the gapped low-energy band edges shifted by the $0.45$~eV photon energy.

The site-resolved projections in Fig.~\ref{fig:ab-graphene}(c) distinguish the contributions of these two groups of sites. Summing the squared $p_z$ overlaps over $A_1$ and $B_2$ identifies the non-dimer contribution, while the corresponding sum over $B_1$ and $A_2$ gives the dimer contribution. The low-energy harmonics bordering the gap are predominantly derived from $A_1$ and $B_2$, whereas the split-off branches carry stronger $B_1$ and $A_2$ character. This distribution reflects the equilibrium electronic structure: strong interlayer hopping between $B_1$ and $A_2$ forms bonding and antibonding combinations, leaving $A_1$ and $B_2$ as the principal
low-energy degrees of freedom.\cite{McCann2006} The projections show that this distinction persists under driving.

The site projections in Fig.~\ref{fig:ab-graphene}(c) identify both
gap edges as predominantly non-dimer in character, but group $A_1$
and $B_2$ together. Because these sites lie on opposite layers, layer-resolved projections further distinguish the contributions within the low-energy non-dimer subspace. Figure~\ref{fig:ab-graphene}(d) presents five momentum cuts at fixed values of $\mathrm{k_x-K_x}$ through the region surrounding K shown in Fig.~\ref{fig:ab-graphene}(a). The lower-
and upper-layer weights are obtained by summing the squared overlaps over the $s$ and $p$ orbitals on $(A_1,B_1)$ and $(A_2,B_2)$, respectively. Near K on the central cut, the branch immediately above the gap has stronger upper-layer character, whereas the branch
below it has stronger lower-layer character. Combined with the non-dimer character identified in Fig.~\ref{fig:ab-graphene}(c), these layer weights associate the upper and lower gap edges primarily with $B_2$ and $A_1$, respectively. The layer contrast
persists on neighboring cuts but weakens away from K. The split-off branches exhibit substantially weaker layer contrast, consistent with the interlayer hybridization of the $B_1$--$A_2$ dimer pair. In the low-energy $(A_1,B_2)$ subspace, the two basis sites belong to opposite layers, so their relative weights characterize the $z$ component of the layer pseudospin. The opposite layer character at the two gap edges is consistent with a light-induced mass term in the effective non-dimer Hamiltonian.\cite{SuarezMorell2012,Qu:2018dc}

\section{Conclusions}

We have extended real-time Floquet analysis in \texttt{Octopus} with equilibrium-band projections, atom- and orbital-resolved projections, and a weighted Floquet DOS for both scalar and spinor wavefunctions. Because all three diagnostics reuse the same reconstructed harmonics $\ket{u^{(n)}_{\alpha\mathbf{k}}}$, they resolve the microscopic composition of light-dressed states with minimal overhead beyond the real-time TDDFT propagation. In monolayer 1H-WS$_2$ with SOC, equilibrium-band and W $d$-orbital projections trace how spin-compatible optical matrix elements and energy detunings mix valence and conduction character across sidebands near K$'$, while leaving replicas near K largely parent-band-like. In Bernal bilayer graphene under LCPL driving, site- and layer-resolved projections identify the harmonics bordering the light-induced gap near K as predominantly non-dimer $A_1$ and $B_2$ states on opposite layers, consistent with a light-induced layer-asymmetric mass term.

Retaining the complex projection amplitudes and spinor structure enables several direct extensions. Evaluated on two-dimensional momentum meshes, the reconstructed harmonics provide a basis for computing Floquet Berry curvature, topological invariants,\cite{Lindner2020,lesko2026,kim2026,fragkos2026} and light-dressed spin or orbital textures, while the complex overlaps enter photoemission matrix elements governing circular dichroism and sublattice interference in TrARPES.\cite{schuler2020circular,SYZhou2024spot,fan2025floquet,fragkos2026symmetry} Likewise, combining inter-harmonic transition matrix elements with Floquet-state occupations will allow first-principles predictions of polarization-dependent weak-probe absorption.\cite{Giovannini_2020,Tiwari2025} More broadly, because these projections operate directly on real-time TDDFT trajectories rather than an explicit monochromatic Hamiltonian, they apply equally to phonon-\cite{hubener2018phonon} and exciton-driven\cite{pareek2026driving,li2026exciton} Floquet states, multicolor drives, and sliding-window analyses across realistic laser pulses.\cite{li2026first}

\section*{Acknowledgments}
This work was supported by the Cluster of Excellence ``CUI: Advanced Imaging of Matter'' of the Deutsche Forschungsgemeinschaft (DFG) -- EXC 2056 -- project ID 390715994, the European Research Council (ERC-2024-SyG-UnMySt -- 101167294), the European Union Marie Sk\l{}odowska-Curie Doctoral Networks (TIMES, Grant No.~101118915; and SPARKLE, Grant No.~101169225), the Max Planck--New York City Center for Non-Equilibrium Quantum Phenomena, and the Italian Ministry of University and Research (MUR) under PRIN 2022 (Grant No.~2022PX279E\_003). The Flatiron Institute is a division of the Simons Foundation.

\section*{Author declarations}
\subsection*{Conflict of interest}
The authors have no conflicts to disclose.

\subsection*{Author contributions}
\textbf{Benshu Fan:} Conceptualization (equal); Formal analysis (equal); Investigation (lead); Methodology (equal); Software (equal); Validation (lead); Visualization (lead); Writing -- original draft (lead); Writing -- review \& editing (lead).
\textbf{Umberto De Giovannini:} Formal analysis (supporting); Methodology (supporting); Validation (supporting); Writing -- review \& editing (supporting).
\textbf{Hannes H\"ubener:} Conceptualization (equal); Formal analysis (equal); Methodology (equal); Software (equal); Supervision (equal); Writing -- review \& editing (supporting).
\textbf{Angel Rubio:} Conceptualization (equal); Funding acquisition (lead); Project administration (lead); Resources (lead); Supervision (equal); Writing -- review \& editing (supporting).

\section*{Data availability}
The related real-time Floquet analysis routines are implemented in the \texttt{Octopus} code,\cite{tancogne2020octopus,tancogne2026extending} which is publicly available at \url{https://gitlab.com/octopus-code/octopus}; further information is provided on the official website at \url{https://www.octopus-code.org/documentation/main/}. The \texttt{Octopus} input files used to reproduce the calculations
in this study are openly available on Zenodo at
\url{https://doi.org/10.5281/zenodo.24906078}.\cite{fan2026data}

\section*{References}
\bibliography{references}
\end{document}